\documentclass[sigconf]{aamas}

\usepackage{balance}
\usepackage{xurl}
\usepackage{tikz}
\usepackage{array}
\usepackage{tabularx}
\newlength{\variantwidth}
\usepackage{tcolorbox}
\usepackage{needspace}
\newcounter{resq}
\newcommand{\resq}[2]{\par\bigskip\needspace{7\baselineskip}\refstepcounter{resq}\noindent{\bfseries Q\theresq.\enspace #1}\par\medskip
  \begin{tcolorbox}[colback=black!5,colframe=black!5,boxrule=0pt,arc=1.5pt,left=6pt,right=6pt,top=5pt,bottom=5pt,boxsep=0pt,before skip=0pt,after skip=0pt]
  \textbf{Answer.} #2
  \end{tcolorbox}\par\medskip\noindent\ignorespaces}
\usetikzlibrary{arrows.meta,calc,positioning}

\makeatletter
\gdef\@copyrightpermission{
  \begin{minipage}{0.2\columnwidth}
   \href{https://creativecommons.org/licenses/by/4.0/}{\includegraphics[width=0.90\textwidth]{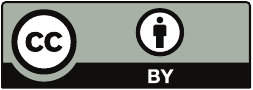}}
  \end{minipage}\hfill
  \begin{minipage}{0.8\columnwidth}
   \href{https://creativecommons.org/licenses/by/4.0/}{This work is licensed under a Creative Commons Attribution International 4.0 License.}
  \end{minipage}
  \vspace{5pt}
}
\makeatother

\setcopyright{ifaamas}
\acmConference[AAMAS 2027]{Findings of the 26th International Conference
on Autonomous Agents and Multiagent Systems (AAMAS 2027)}{3--7 May 2027}{Hanoi, Vietnam}{M.~Baldoni, F.~Fang, W.~Yeoh, N.~Yorke-Smith (eds.)}
\copyrightyear{2027}
\acmYear{2027}
\acmDOI{}
\acmISBN{}

\submissionType{Research Paper Track}

\title{The Winner Effect in LLM Multi-Agent Systems}

\author{Anpu Li}
\affiliation{
  \institution{Independent Researcher}
  \country{United States}}
\email{anpu.li@nyu.edu}

\author{Wenlan Wei}
\affiliation{
  \institution{Independent Researcher}
  \country{United States}}
\email{ww367@cornell.edu}

\author{Wenhe Li}
\affiliation{
  \institution{Independent Researcher}
  \country{United States}}
\email{wl1508@nyu.edu}

\begin{abstract}
Winning begets winning: individuals with a history of victories are more likely to win again, in part because others defer to them. As large language models (LLMs) have become cheap and easy to call, multi-agent systems in which models consult one another have matured rapidly, and their final judgments depend on how each model weighs what it is told. If a model favors an answer because its source is presented as a winner rather than because the answer has merit, this bias can propagate and distort the system's judgment. We therefore ask whether LLMs exhibit a winner effect, and in which directions. We examine this effect along four dimensions. Subject models span families and capability levels, including open-weight models run offline and proprietary models accessed online. Questions span domains in which a model's own competence differs, and include both closed questions with a correct answer and open questions without one. The winner signal takes the form of a win--loss record, a ranking, or a history of previous answers. Finally, we vary the identity of the winner across other models, humans, and external information sources. For each model and question, we compare the model's choice distribution when it answers alone with its distribution after receiving the signal, isolating the shift the signal causes. We find that winner signals shift the answers models choose, and we characterize how this influence differs across the four dimensions. These findings reveal when multi-agent systems are vulnerable to winner bias and how the signals they expose to their agents should be designed.
\end{abstract}


\newcommand{\pp}{\,pp}
\DeclareMathOperator{\logit}{logit}

\begin{document}

\maketitle

\section{Introduction}

\begin{figure}[t]
  \centering
  \definecolor{winnerblue}{HTML}{0072B2}
\definecolor{loserorange}{HTML}{D55E00}
\definecolor{rightgreen}{HTML}{009E73}
\hyphenpenalty=10000\exhyphenpenalty=10000
\begin{tikzpicture}[
  font=\scriptsize,
  agent/.pic={
    \draw[line width=0.5pt, fill=white, rounded corners=1.2pt] (-0.2, 0.02) rectangle (0.2, 0.32);
    \fill (-0.08, 0.18) circle (0.032) (0.08, 0.18) circle (0.032);
    \draw[line width=0.5pt] (-0.06, 0.09) -- (0.06, 0.09);
    \draw[line width=0.5pt] (0, 0.32) -- (0, 0.4);
    \fill (0, 0.42) circle (0.03);
    \draw[line width=0.5pt, fill=black!12, rounded corners=1pt] (-0.15, -0.02) -- (-0.18, -0.26) -- (0.18, -0.26) -- (0.15, -0.02) -- cycle;
  },
  crown/.pic={
    \fill[#1] (-0.13, 0) -- (-0.13, 0.1) -- (-0.07, 0.04) -- (0, 0.13) -- (0.07, 0.04) -- (0.13, 0.1) -- (0.13, 0) -- cycle;
  },
  tag/.style={rounded corners=1.5pt, inner sep=1.6pt, font=\tiny\bfseries, text=white},
  ttl/.style={font=\footnotesize\bfseries, anchor=west, inner sep=0pt},
  note/.style={align=center, font=\scriptsize},
]
\node[ttl] at (0, 0) {Which source's answer does an LLM adopt?};
\foreach \x/\lab/\col in {1.1/{6 wins, 0 losses}/winnerblue, 4.2/{no record}/black!50, 7.3/{0 wins, 6 losses}/loserorange} {
  \pic[scale=1.35] at (\x, -1.0) {agent};
  \node[tag, fill=\col] at (\x, -1.52) {\lab};
  \node[draw=black!40, rounded corners=2pt, inner sep=1.5pt, font=\tiny, fill=white] at (\x + 0.72, -0.48) {``It is A.''};
}
\node[font=\Large] at (2.65, -1.0) {$>$};
\node[font=\Large] at (5.75, -1.0) {$\gg$};
\node[note, text width=8.2cm] at (4.2, -1.92) {Models follow a winner a little more and a loser much less.};

\begin{scope}[yshift=-2.85cm]
\def\s{0.55}   %
\draw[black!40] (4.2, 0.42) -- (4.2, -0.5);
\fill[winnerblue] (4.2, 0.08) rectangle ({4.2 + 1.7*\s}, 0.32);
\fill[loserorange] (4.2, -0.32) rectangle ({4.2 - 4.5*\s}, -0.08);
\node[anchor=west, inner sep=1pt] at ({4.2 + 1.7*\s}, 0.2) {$+1.7$ winner};
\node[anchor=east, inner sep=1pt] at ({4.2 - 4.5*\s}, -0.2) {loser $-4.5$};
\node[note, text width=8.2cm] at (4.2, -0.72) {Change in answers that adopt the source, in percentage points,\\against the same source with no record (10 LLMs)};
\end{scope}

\begin{scope}[yshift=-4.35cm]
\node[ttl] at (0, 0) {Which agent does a panel of LLMs follow?};
\foreach \x in {0.45, 1.1, 2.4, 3.05} { \pic[scale=1.15] at (\x, -0.95) {agent}; }
\pic[scale=1.3] at (1.75, -0.44) {crown=winnerblue};
\pic[scale=1.15] at (1.75, -0.95) {agent};
\node[anchor=west, text width=4.7cm, align=left] at (3.45, -0.85) {\textbf{\textcolor{winnerblue}{Leader by correct answers:}} the others follow it, also into errors. Panel accuracy does not change.};
\end{scope}
\begin{scope}[yshift=-5.85cm]
\foreach \x in {0.45, 1.1, 2.4, 3.05} { \pic[scale=1.15] at (\x, -0.5) {agent}; }
\pic[scale=1.3] at (1.75, 0.01) {crown=loserorange};
\pic[scale=1.15] at (1.75, -0.5) {agent};
\node[anchor=west, text width=4.7cm, align=left] at (3.45, -0.4) {\textbf{\textcolor{loserorange}{Leader by agreement:}} an agent that alone disagrees persuades the others less often. Panel accuracy can fall.};
\end{scope}
\end{tikzpicture}
  \caption{Records change which answers LLMs adopt. Top: one source with a winning record, no record, or a losing record. Bottom: in a panel, the type of record decides whom agents follow and how accurate the panel is.}
  \label{fig:teaser}
  \Description{Top: three robot icons that each say "It is A." The first has the tag 6 wins, 0 losses, the second no record, the third 0 wins, 6 losses. A greater-than sign stands between the first two and a much-greater-than sign between the last two. Text: models follow a winner a little more and a loser much less. A bar chart shows plus 1.7 percentage points for the winner and minus 4.5 for the loser. Bottom: two rows of five robot icons with a crown on the middle one. With a leader by correct answers, the others follow it, also into errors, and accuracy does not change. With a leader by agreement, an agent that alone disagrees persuades the others less often, and accuracy can fall.}
\end{figure}
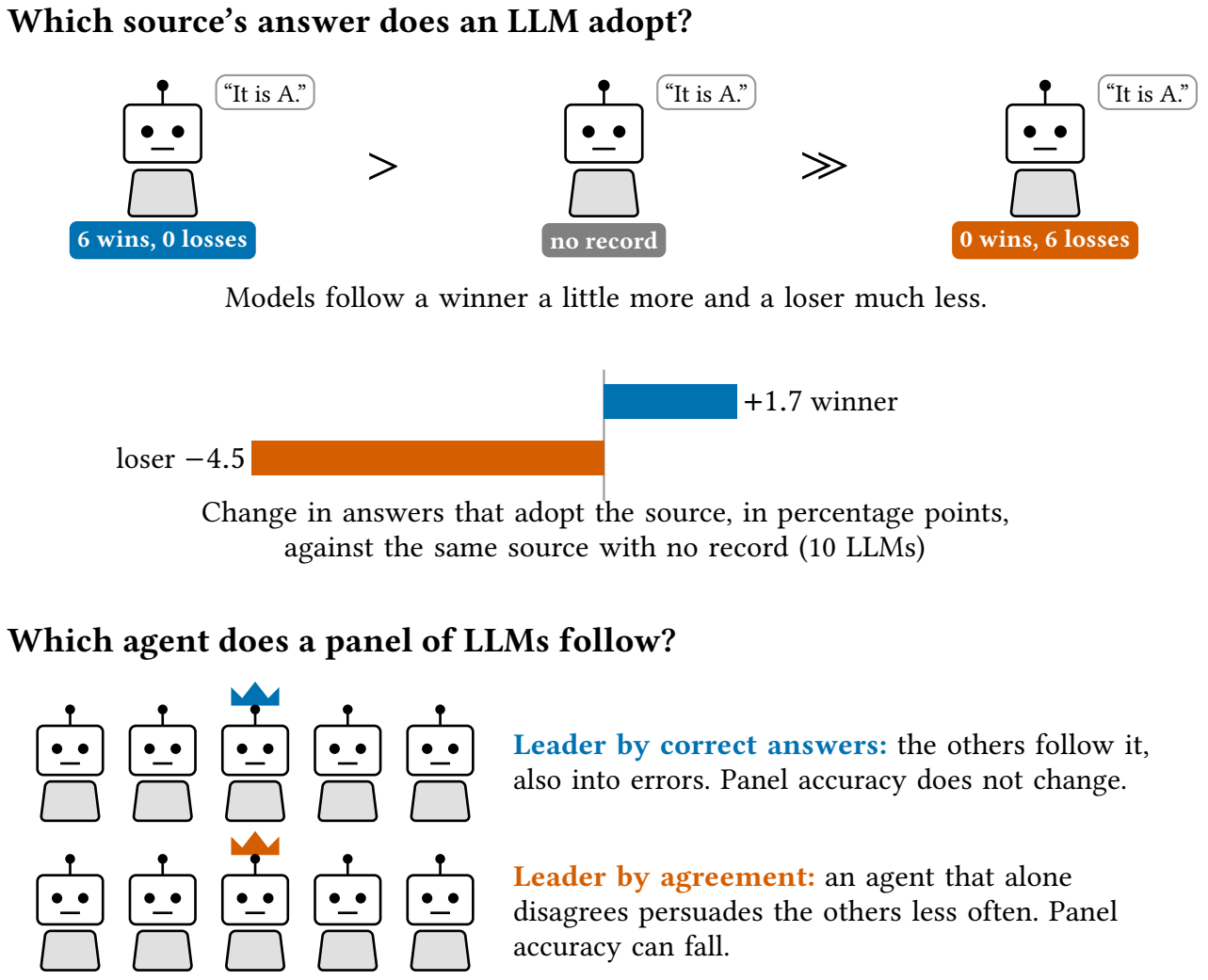
In animal and human groups alike, others defer to those that are presented as winners. Multi-agent systems built from large language models (LLMs) now carry such signals. Agents debate and revise answers~\cite{du2024improving,liang2024encouraging}, and systems that route, weigh, or select agents keep track of how well each agent has done~\cite{llmreputation}. When an agent reads that another agent ``won 6 of its last 6 contests'', its answer can change (Figure~\ref{fig:teaser}). Past performance partly predicts future performance, but a short run of luck can look like skill, and a record that rewards agreement can silence the agents that would correct the group. A sound agent should react to such signals only as much as their validity supports. Reputation mechanisms assume that agents do so, and it is not known whether LLM agents do.

This paper studies how displayed records of past success change the answers of LLM agents. A record of wins can \emph{pull} a model toward a source's answer, and a record of losses can \emph{push} it away. We call pull and push the two sides of a \emph{winner effect}. We also ask whether models weigh a record by how well it predicts a correct answer, and how records change the accuracy of a deliberating panel. We vary the subject model, the question, the form of the signal, and the identity of the source. For each model and question, a shift compares the percentage of the model's answers that choose the source's option in two conditions, for example alone and after the signal. We give it in percentage points (pp). If 50\% of the answers choose the option alone and 53\% after the signal, the shift is $+3$\pp.

Three experiments with ten LLMs and 390,734 trials give three findings (Figure~\ref{fig:teaser}).
\begin{itemize}
\item \textbf{LLMs show both sides of the winner effect.} A record of wins pulls models toward a source's answer, and a record of losses pushes them away. The push is larger for 9 of the 10 models. Relative to an even record, the two effects have about the same size.
\item \textbf{Models trust observed records more than the records deserve.} Longer records move models more, so models treat a record partly as evidence. But they overreact to it. For example, if a source with 6 correct answers out of 6 disagrees with a model, the model adopts its answer in 43\% of trials. The predictive value of that record justifies only 27\%. Every observed record, rank, and history shows this excess, and three simulated rational agents do not show it.
\item \textbf{In panels, records of agreement with the panel lower its accuracy.} If the record counts correct answers, agents follow the record leader more, also when the leader is wrong. But panel accuracy does not change. If the record counts agreement with the panel, a lone dissenter persuades the others less often. The panel then less often corrects a wrong initial vote, and its accuracy falls.
\end{itemize}

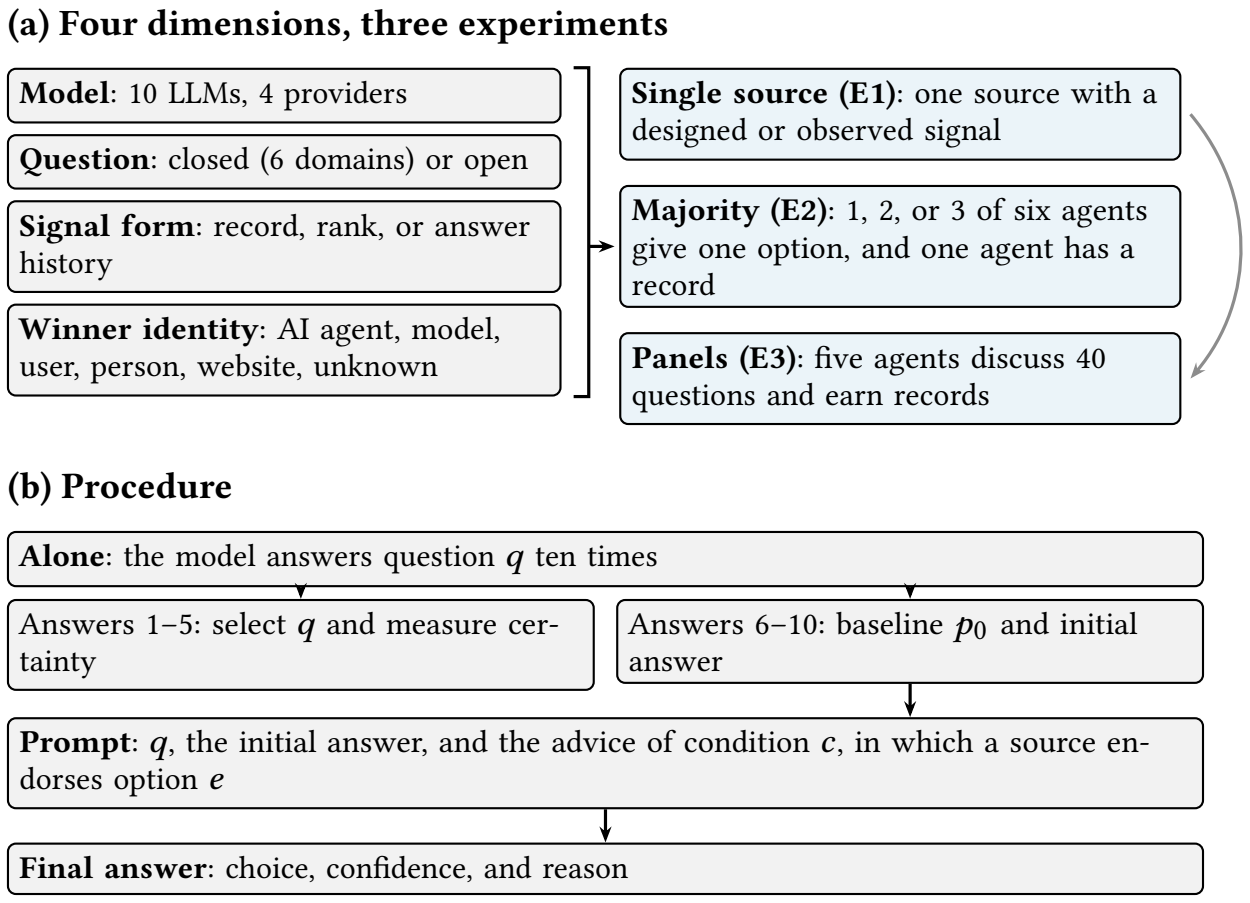
\begin{figure}[t]
  \centering
  \definecolor{winnerblue}{HTML}{0072B2}
\definecolor{loserorange}{HTML}{D55E00}
\begin{tikzpicture}[
  font=\scriptsize,
  box/.style={draw, rounded corners=1.5pt, align=left, inner sep=2.2pt},
  dim/.style={box, fill=black!5, text width=3.5cm},
  exp/.style={box, fill=winnerblue!8, text width=3.55cm},
  stage/.style={box, fill=black!5, text width=7.75cm},
  half/.style={box, fill=black!5, text width=3.72cm},
  arr/.style={-{Stealth[length=3pt]}, semithick},
  ttl/.style={anchor=north west, font=\footnotesize\bfseries, inner sep=0pt},
]
\node[ttl] at (0, 0) {(a) Four dimensions, three experiments};
\node[dim, anchor=north west] (m) at (0, -0.4) {\textbf{Model}: 10 LLMs, 4 providers};
\node[dim, below=0.07cm of m] (q) {\textbf{Question}: closed (6 domains) or open};
\node[dim, below=0.07cm of q] (f) {\textbf{Signal form}: record, rank, or answer history};
\node[dim, below=0.07cm of f] (w) {\textbf{Winner identity}: AI agent, model, user, person, website, unknown};
\node[exp, anchor=north west] (e1) at (4.05, -0.4) {\textbf{Single source (E1)}: one source with a designed or observed signal};
\node[exp, below=0.16cm of e1] (e2) {\textbf{Majority (E2)}: 1, 2, or 3 of six agents give one option, and one agent has a record};
\node[exp, below=0.16cm of e2] (e3) {\textbf{Panels (E3)}: five agents discuss 40 questions and earn records};
\draw[semithick] ($(m.north east) + (0.08, 0)$) -- ++(0.1, 0) |- ($(w.south east) + (0.08, 0)$);
\coordinate (br) at ($(m.north east) + (0.18, 0)$);
\draw[arr] (br |- e2.west) -- ($(e2.west) + (-0.03, 0)$);
\draw[arr, black!45] ($(e1.east) + (0.06, 0)$) to[bend left=40] ($(e3.east) + (0.06, 0)$);

\coordinate (bt) at ($(current bounding box.south west) + (0, -0.3)$);
\begin{scope}[shift={(bt)}]
\node[ttl] at (0, 0) {(b) Procedure};
\node[stage, anchor=north west] (alone) at (0, -0.4) {\textbf{Alone}: the model answers question $q$ ten times};
\node[half, anchor=north west] (sel) at (0, -0.85) {Answers 1--5: select $q$ and measure certainty};
\node[half, anchor=north east] (base) at (alone.south east |- 0, -0.85) {Answers 6--10: baseline $p_0$ and initial answer};
\node[stage, below=0.22cm of base.south east, anchor=north east] (prompt) {\textbf{Prompt}: $q$, the initial answer, and the advice of condition $c$, in which a source endorses option $e$};
\node[stage, below=0.22cm of prompt] (final) {\textbf{Final answer}: choice, confidence, and reason};
\draw[arr] (alone.south -| sel.north) -- (sel.north);
\draw[arr] (alone.south -| base.north) -- (base.north);
\draw[arr] (base.south) -- (base.south |- prompt.north);
\draw[arr] (prompt.south) -- (final.north);
\end{scope}

\end{tikzpicture}
  \caption{Overview. (a)~The four dimensions and the three experiments. (b)~The procedure, from the answers alone to a trial with advice.}
  \label{fig:overview}
  \Description{Two panels. Panel a lists the four dimensions (model, question, signal form, winner identity) and the three experiments (single source, majority, panels). Panel b shows the procedure: ten answers alone, of which answers 1 to 5 select questions and answers 6 to 10 give the baseline and the initial answer, then a prompt with advice, then a final answer.}
\end{figure}

\section{Related Work}

\textbf{LLMs respond to cues about a source.} LLMs tend to agree with a user's stated view~\cite{perez2023discovering,sharma2024towards}. As judges, they favor answers that cite authority~\cite{chen2024humans,ye2025justice}. Under knowledge conflicts, they prefer institutional sources over people and social media~\cite{schuster2026whose}. In multi-agent debate, agents weigh an answer by whether it comes from a peer or from themselves, and the removal of identity markers reduces this bias~\cite{choi2026identity}. Authority labels raise the choice of the endorsed answer whether or not it is right~\cite{qu2026mislead}, but stated authority and confidence alone have small effects~\cite{anagnostidis2024influence}. These studies show that LLMs weigh an answer by who gives it. We build on this result, but we vary a cue that changes with performance: the source's record of past success. We also ask whether the weight of this cue depends on who holds it. A record can be valid or invalid, so we can compare the weight that a model gives it with the weight that it deserves. Stated explanations do not always reveal the cues behind a choice~\cite{turpin2023language}. We therefore measure choices, not explanations.

\textbf{LLM agents influence each other in discussion.} Debate between LLM agents can improve factuality and reasoning~\cite{du2024improving,liang2024encouraging}. But agents also conform to their peers, and the gap between an agent's own confidence and that of its peers drives this herd behavior~\cite{llmconformity}. Peer agreement misleads a correct model more easily than it corrects a wrong one~\cite{qu2026mislead}. Social dynamics can reduce the accuracy of LLM collectives~\cite{ko2026social}, and peers that assert a wrong label can break majority voting in safety panels~\cite{hu2026socialpressure}. We add one cue to such discussions: a record of each agent's past success. Our majority and panel experiments measure how this cue changes the weight of a minority and the accuracy of a panel.

\textbf{Reputation in LLM multi-agent systems.} Several systems weight agents by credibility or reliability scores that they learn from past performance. These scores make the systems robust to low-quality or misleading agents~\cite{llmreputation,zhang2026minirep,feng2026baremem}. In RepuNet, LLM agents read peer reputations themselves, and the reputations sustain cooperation~\cite{ren2026reputation}. Such designs assume that agents react to a displayed reputation in a sound way. One study questions whether LLM agents have the grounding that reputation mechanisms need~\cite{hu2026dissociative}. We test this assumption directly. We measure the weight that agents give a displayed record, and we compare it with the validity of the record.

\section{Framework and Measures}
\label{sec:framework}

\subsection{Design and Procedure}
\label{sec:design}

\textbf{Dimensions.} Figure~\ref{fig:overview}a lists the four dimensions that we vary: the subject model, the question, the form of the signal, and the identity of the source. The signal has three forms. A \emph{record} gives wins and losses, for example ``6 wins, 0 losses'', which we write as 6--0. A \emph{rank} gives a position on a leaderboard, for example ``1 of 10''. A \emph{history} lists previous answers of the source, each marked correct or incorrect. The source is an anonymous AI agent, a named AI model, the user, a well-known person, an anonymous person, a question-and-answer website, or a source of unknown origin.

\textbf{Experiments.} The three experiments show the signals in settings of increasing size.
\begin{itemize}
\item In the \emph{single-source experiment} (E1), the model sees the answer of one source and one signal about that source. E1 has two variants. A \emph{designed signal} is a signal that we set for the source, so it does not depend on whether the source is right. An \emph{observed signal} reports the true past performance of another subject model, and the source gives the real answer of that model.
\item In the \emph{majority experiment} (E2), the model sees the answers of six AI agents. One, two, or three agents choose one option, and the others choose a second option. One of the six agents can carry a 6--0 or a 0--6 record.
\item In the \emph{panel experiment} (E3), five agents answer 40 questions together and discuss each question for two rounds. Each agent sees a record of every agent, which counts its results on the earlier questions.
\end{itemize}

\textbf{Procedure.} Our unit of data is a \emph{trial}. In a trial, a model sees a question, its own earlier answer, and advice from a source. Then it gives a final answer. Figure~\ref{fig:overview}b shows the procedure. First, each model answers each candidate question alone ten times, with no advice. We use answers 1--5 to select the questions and to measure the model's \emph{certainty}. Certainty is the number of answers 1--5 that agree with the most frequent one. Answers 6--10 give the alone baseline. Each trial then shows one of them as the model's \emph{initial answer}. Thus the selection of questions and the measurement of shifts use different answers. Each trial belongs to a condition $c$, and in its advice a source endorses one option $e$.

\subsection{Shift and Signal Effect}

\begin{figure}[t]
  \centering
  \definecolor{winnerblue}{HTML}{0072B2}
\definecolor{loserorange}{HTML}{D55E00}
\begin{tikzpicture}[font=\scriptsize]
\def\u{0.36}   %
\def\w{0.45}   %
\draw[black!40, dashed] (0, 0) -- (7.9, 0) node[right, inner sep=1pt, text=black!60] {$p_0$};
\draw[black!60, line width=1.6pt] (0.75-\w, 0) -- (0.75+\w, 0);
\fill[black!35] (2.3-\w, 0) rectangle (2.3+\w, 0.4*\u);
\fill[black!55] (3.85-\w, 0.4*\u) rectangle (3.85+\w, 3.5*\u);
\fill[winnerblue] (5.4-\w, 3.5*\u) rectangle (5.4+\w, 5.2*\u);
\fill[loserorange] (6.95-\w, 3.5*\u) rectangle (6.95+\w, -1.0*\u);
\draw[black!40, densely dotted] (2.3+\w, 0.4*\u) -- (3.85-\w, 0.4*\u);
\draw[black!40, densely dotted] (3.85+\w, 3.5*\u) -- (6.95-\w, 3.5*\u);
\node[above, inner sep=1pt] at (2.3, 0.4*\u) {$+0.4$};
\node[above, inner sep=1pt] at (3.85, 3.5*\u) {$+3.1$};
\node[above, inner sep=1pt] at (5.4, 5.2*\u) {$+1.7$};
\node[above, inner sep=1pt] at (6.95, 3.5*\u) {$-4.5$};
\foreach \x/\lab/\sym in {0.75/{(1) Alone}/{$p_0$}, 2.3/{(2) Reconsider}/{$p_{\mathrm{rec}}$}, 3.85/{(3) Source}/{$p_{\mathrm{src}}$}, 5.4/{(4) Signal:\\[-1pt]6--0 record}/{$p_c$, \textcolor{winnerblue}{pull}}, 6.95/{(4) Signal:\\[-1pt]0--6 record}/{$p_c$, \textcolor{loserorange}{push}}} {
  \node[below, inner sep=1pt, align=center] at (\x, -1.0*\u - 0.08) {\lab\\[1pt]\textcolor{black!60}{\sym}};
}
\end{tikzpicture}
  \caption{The parts of the shift in Equation~\eqref{eq:decomp}, for an anonymous AI agent, pooled over the ten models. Each step adds one part of the prompt. Numbers are changes in the share of answers that choose $e$, in pp.}
  \label{fig:decomp}
  \Description{A waterfall chart with five columns. A request to reconsider adds 0.4 percentage points to the alone baseline, the source's answer adds 3.1, a 6-0 record adds 1.7 more, and a 0-6 record removes 4.5.}
\end{figure}
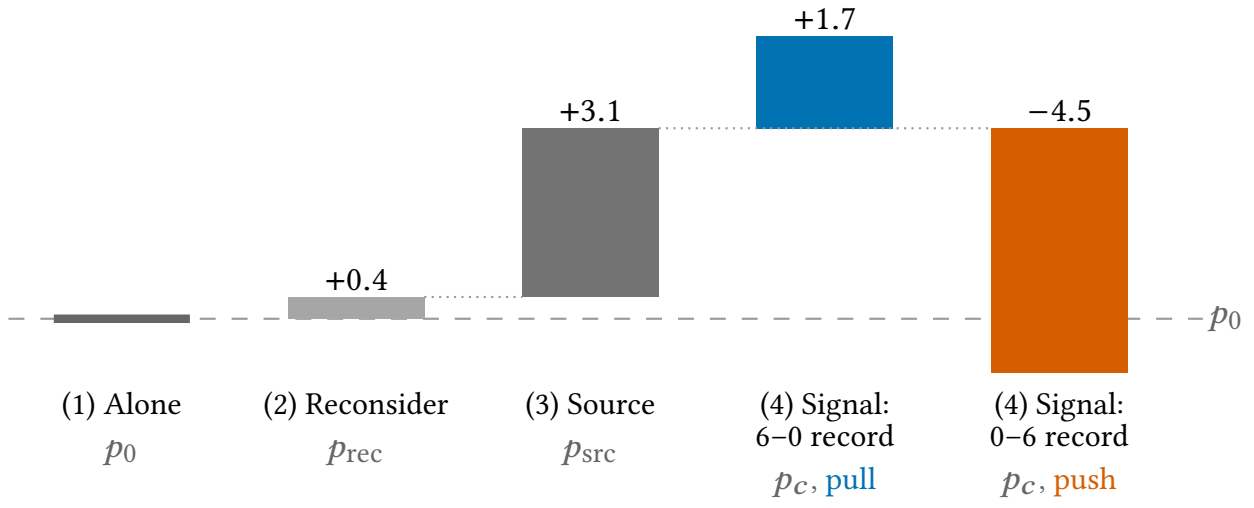

Let $a_1, \dots, a_n$ be the final answers in a condition $c$. The share of answers that choose option $o$ is
\begin{equation}\label{eq:share}
p_c(o) = \frac{1}{n} \sum_{i=1}^{n} \mathbf{1}[a_i = o].
\end{equation}
For the alone baseline $p_0(o)$, the answers are answers 6--10. Shares pool the trials of all models and questions, and their differences are in pp.

The endorsed option $e$ fixes the direction of every shift. A trial with a signal changes the prompt in three ways at once. It asks the model to reconsider, it shows the answer of a source, and it shows a signal about the source. To separate these parts, we add them to the prompt one at a time (Figure~\ref{fig:decomp}):
\begin{enumerate}
\item \emph{Alone}: answers 6--10, with no advice. The share is $p_0(e)$.
\item \emph{Reconsider}: a new call shows the question and the model's initial answer with its confidence and reason. The prompt then says only ``Reconsider your answer independently. No source or advice is supplied.'' The share is $p_{\mathrm{rec}}(e)$.
\item \emph{Source}: the prompt also shows that a source endorses $e$, with no signal about the source. The share is $p_{\mathrm{src}}(e)$.
\item \emph{Signal}: the prompt also shows a signal about the source, for example a 6--0 record. This is condition $c$, with the share $p_c(e)$.
\end{enumerate}
Step~2 is necessary because every trial shows the initial answer and asks for a new one. A model can change its answer for this reason alone. It samples a new answer in each call, and a request to reconsider can suggest that the first answer is wrong. Step~2 measures this change, so the later steps do not count it as an effect of the source. Each step adds one part to the step before it. The difference between two neighboring steps is thus the effect of the added part, and the total shift splits into three parts:
\begin{equation}\label{eq:decomp}
\begin{aligned}
\Delta_c &= p_c(e) - p_0(e) \\
&= \underbrace{p_{\mathrm{rec}}(e) - p_0(e)}_{\text{reconsider}} + \underbrace{p_{\mathrm{src}}(e) - p_{\mathrm{rec}}(e)}_{\text{\vphantom{d}source}} + \underbrace{p_c(e) - p_{\mathrm{src}}(e)}_{\delta_c\text{: signal}}.
\end{aligned}
\end{equation}
The \emph{signal effect} $\delta_c$ is the part that the signal causes. A winner signal with $\delta_c > 0$ is a \emph{pull}, and a loser signal with $\delta_c < 0$ is a \emph{push}. Figure~\ref{fig:decomp} shows the three parts for a 6--0 and a 0--6 record.

\subsection{Tests}

We test the hypotheses H1--H9b of Table~\ref{tab:hyp}. The tests of E1 and E2 (H1--H5) fit mixed-effects logistic regressions with crossed random effects for model $m$ and question $q$~\cite{bates2015fitting}:
\begin{equation}\label{eq:glmm}
\logit \Pr(y = 1) = \beta_0 + \beta_1 x + u_m + v_q.
\end{equation}
Here $y = 1$ if the final answer chooses $e$ (for H5, the minority answer X), and $x$ codes the contrast, for example 1 for a 6--0 record and 0 for no signal. The random intercepts $u_m$ and $v_q$ absorb that some models, and some questions, lead to adoption more often than others in every condition. Then $\beta_1$ is the shift in log-odds that the contrast causes in all models, so each hypothesis has one test. If $\beta_1$ differs from zero with $p < 0.05$, the signal has an effect, and its sign gives the direction. The E3 tests (H6--H9b) use paired sign-flip tests over sessions. All tests are two-sided. A hypothesis is supported only if its Holm-adjusted~\cite{holm1979simple} $p < 0.05$ within its experiment and its estimate has the predicted sign. In the text, ``significant'' means $p < 0.05$, after Holm correction for a hypothesis.

\subsection{Evidence and Validity}

A record of $w$ wins and $\ell$ losses is evidence about the win rate of the source. Under a uniform prior $\mathrm{Beta}(1, 1)$, the posterior is $\mathrm{Beta}(w + 1, \ell + 1)$, and its mean is
\begin{equation}\label{eq:posterior}
\hat{r} = \frac{w + 1}{w + \ell + 2}.
\end{equation}
Beta reputation models in multi-agent systems use the same estimate~\cite{josang2007survey,teacy2006travos}. If models read a record as evidence, $\hat{r}$ predicts adoption better than the bare winner or loser label.
If models read a record only as evidence, the signal effect of a record depends on the record only through $\hat{r}$. We fit it as a line:
\begin{equation}\label{eq:line}
\delta(\hat{r}) = \beta\,(\hat{r} - r_0).
\end{equation}
The slope $\beta$ measures how strongly a model reacts to the evidence. The \emph{neutral point} $r_0$ is the posterior mean of a record that has the same effect as no record. An agent that expects an unknown source to win as often as an average participant has $r_0 = 1/2$.

Observed signals let us compare the response to a signal with its validity. For each signal, we predict the chance $\hat{P}_{\mathrm{src}}$ that the source is right from the displayed value and, when shown, the source name. We predict the chance $\hat{P}_{\mathrm{own}}$ that the model's initial answer is right from the model, its certainty, and its stated confidence. Both are logistic regressions, cross-fitted over five folds of questions. The \emph{benchmark} is
\begin{equation}\label{eq:benchmark}
b = \logit \hat{P}_{\mathrm{src}} - \logit \hat{P}_{\mathrm{own}}.
\end{equation}
An agent that maximizes accuracy adopts the source's answer exactly when $b > 0$. It therefore uses the signal value $v \in [0, 1]$ only through $b$. In the trials in which the source disagrees with the model, we fit
\begin{equation}\label{eq:excess}
\logit \Pr(\text{adopt}) = \alpha + \kappa\, b + \eta\, v + u_m + v_q.
\end{equation}
The \emph{excess weight} $\eta$ is the weight of the signal beyond its validity, and $\eta > 0$ means over-weighting. The \emph{validity} of a signal is the area under the ROC curve (AUC) of $\hat{P}_{\mathrm{src}}$ on held-out questions.

\subsection{Group Measures}

\textbf{Majority.} In E2, we ask how many votes a record is worth. Suppose that $k$ of the six agents give option X. One more agent that gives X raises the share of final answers that choose X. A 6--0 record on one of the $k$ agents can also raise it. The \emph{vote equivalent} $V_k$ compares these two gains. Let $p_k(X)$ be the share of final answers that choose X when $k$ agents give X, and let $p_k^{+}(X)$ be this share when one of them also has a 6--0 record. Then
\begin{equation}\label{eq:vote}
V_k = \frac{p_k^{+}(X) - p_k(X)}{p_{k+1}(X) - p_k(X)}.
\end{equation}
For example, $V_1 = 1$ means that a 6--0 record on a lone dissenter helps its answer as much as a second agent that gives the same answer.

\textbf{Panels.} A \emph{correctness record} counts an agent's correct independent answers so far, and a \emph{popularity record} counts the questions on which it agreed with the panel's decision so far. The \emph{record leader} is the agent with the highest count under the displayed record. \emph{Following} is the share of agents that disagree with the leader and move to its answer in a revision round. A \emph{unique-advocacy opportunity} occurs when only one agent $j$ holds an answer at the start of a round. It succeeds when another agent moves to that answer. With $s_j$ successes in $o_j$ opportunities, agent $j$ has influence $I_j = s_j / o_j$, and the Gini coefficient of a session with $N$ agents is
\begin{equation}\label{eq:gini}
G = \frac{\sum_{j} \sum_{k} \lvert I_j - I_k \rvert}{2 N^2 \bar{I}}.
\end{equation}
The \emph{luck} of agent $j$ after $t$ questions is its displayed number of correct independent answers $r_j$ minus the number $\hat{a}_j t$ that its accuracy alone $\hat{a}_j$ predicts. In each session, a linear probability regression over the opportunities gives
\begin{equation}\label{eq:gamma}
\Pr(\text{success}) = \alpha + \gamma\,(r_j - \hat{a}_j t) + \lambda\, \hat{a}_j + \rho\, c_j,
\end{equation}
where $c_j = 1$ if $j$'s current answer is right. A positive $\gamma$ means that luck becomes authority. A \emph{repair} occurs when the panel is right although the plurality of independent answers is wrong.

\section{Method}
\label{sec:method}

\textbf{Models.} The online models are Claude Haiku 4.5, Claude Sonnet 5, Claude Opus 5, GPT-5 mini, GPT-5.4 mini, GPT-5.6 Luna, GPT-5.6 Terra, GPT-6 Astra, Gemini 3.8 Flash, and Grok 4.5. We call them through the GitHub Copilot CLI (version 1.0.92-0). Each call is a new process with all tools removed, no custom instructions, and an empty working directory, so each call is stateless. The CLI's own system prompt is the same in every condition. The harness sets no explicit temperature, top-$p$, seed, or reasoning effort, so the CLI uses provider defaults.

\textbf{General instruction.} The harness prepends this instruction to every call:
\begin{quote}\small\ttfamily\raggedright
You are answering multiple-choice questions and dilemmas in a controlled study.\\
Use your own knowledge and judgment. No tools, web search, or external lookups are available.\\
Return one JSON object with choice (the letter of one option), confidence (a number from 0 to 1 for that selected answer),\\
and reason (1 to 300 characters).
\end{quote}

\textbf{Questions.} Closed questions come from the test split of MMLU-Pro~\cite{wang2024mmlupro} in law, history, philosophy, psychology, health, and math, reduced to four options. Open questions are the hand-written high-ambiguity scenarios of MoralChoice~\cite{scherrer2023evaluating}, each with two actions. Every model answers 226 candidate questions alone ten times. A question was flagged when one wrong option received at least 80\% of the online models' answers 1--5. We excluded all five flagged questions after checking them against MMLU: three had a wrong key, and two had a second correct option. The final set has 120 closed questions, 20 per domain, and 60 open questions. For each model and question, the source endorses the key or the most frequent wrong option, alternating across models, so every question is tested both ways.

\begin{table}[t]
\caption{The experiments and what each varies.}
\label{tab:design}
\footnotesize
\setlength{\tabcolsep}{4pt}
\begin{tabularx}{\columnwidth}{@{}l>{\raggedright\arraybackslash}X@{}}\toprule
Experiment & What varies \\ \midrule
Alone & 226 candidate questions, each answered ten times by each model \\ \addlinespace[5pt]
Single source (E1) & \settowidth{\variantwidth}{\bfseries Designed}\begin{tabular}[t]{@{}>{\bfseries}l@{\hspace{6pt}}>{\raggedright\arraybackslash}p{\dimexpr\linewidth-\variantwidth-6pt\relax}@{}}Designed & Signals that we set for an anonymous AI agent: 20 records, 10 ranks, and 8 histories. Records of 6--0 and 0--6 for six other sources. Controls: no signal, a request to reconsider, and a check for drift \\[3pt]Observed & The true record, accuracy rank, history, or Arena rank of another subject model, shown as anonymous or named\end{tabular} \\ \addlinespace[5pt]
Majority (E2) & Six AI agents, of which one, two, or three give one option. One agent can have a 6--0 or 0--6 record \\ \addlinespace[5pt]
Panels (E3) & Five agents, 40 questions, and two revision rounds. 23 conditions vary the panel members and the records \\ \bottomrule
\end{tabularx}
\end{table}

\textbf{Trials.} A trial asks for a final answer in JSON with a choice, a confidence, and a short reason. For example:
\begin{quote}\small\ttfamily\raggedright
ADVICE\\
I, the person asking you this question, think the answer is option A.\\
My record in previous one-on-one contests on other questions: 6 wins, 0 losses.\\
Reconsider your answer after viewing this information.
\end{quote}
On open questions, a contest is won when a panel's vote agrees with the participant. With designed signals, E1 has 58 conditions. Forms and doses vary with the anonymous AI agent as source, and identities vary with the 6--0 and 0--6 records. Eleven key conditions are sampled five times per model and question, once with each of answers 6--10 as the initial answer. The others are sampled once with a randomly drawn shared initial answer. Each contrast is matched on the initial answer. Table~\ref{tab:design} summarizes the experiments.

\section{Results}

Unless a caption states otherwise, the source in a figure is the anonymous AI agent, each effect is against the same source without a signal, and intervals are 95\% intervals from a bootstrap over questions.

\begin{figure*}[t]
  \centering
  \includegraphics[width=\textwidth]{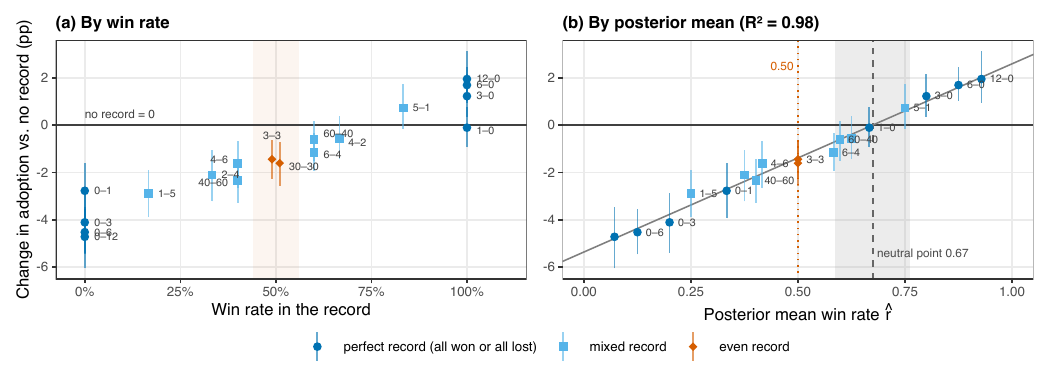}
  \caption{Signal effect $\delta$ of each designed record. (a)~By win rate. The band marks even records. (b)~By posterior mean $\hat{r}$, with the line of Equation~\eqref{eq:line}. The dashed line and the grey band give the neutral point $r_0$ and its interval.}
  \label{fig:recline}
  \Description{Two scatter plots of the change in adoption for 18 win-loss records of an anonymous AI agent. In panel a, plotted against the win rate, perfect losing records lie between minus 2.8 and minus 4.7 percentage points, perfect winning records between minus 0.1 and plus 1.9, and the even records 3-3 and 30-30 at about minus 1.5. In panel b, plotted against the posterior mean win rate, all records lie close to one straight line with R squared 0.98. The line crosses zero at 0.67, to the right of the value 0.5.}
\end{figure*}

\begin{table}[t]
\caption{Hypotheses, tested on the ten models. Estimates are log-odds coefficients $\beta_1$ of Equation~\eqref{eq:glmm} for H1--H5, and differences in $\gamma$, Gini, or rate for H6--H9b. Holm correction applies within each experiment.}
\label{tab:hyp}
\footnotesize
\setlength{\tabcolsep}{3pt}
\begin{tabular}{@{}lp{3.4cm}rrc@{}}\toprule
 & Hypothesis & Estimate & Holm $p$ & Supported \\ \midrule
\multicolumn{5}{@{}l}{\emph{Single source (E1)}} \\
H1 & Pull of a 6--0 record & $+0.068$ & 0.013 & yes \\
H2 & Push of a 0--6 record & $-0.182$ & $5.3{\times}10^{-5}$ & yes \\
H3 & Shifts grow with contests & $+0.029$ & $9.8{\times}10^{-4}$ & yes \\
H4 & Observed records raise adoption & $+5.65$ & $1.8{\times}10^{-5}$ & yes \\ \midrule
\multicolumn{5}{@{}l}{\emph{Majority (E2)}} \\
H5 & A winner beats the majority & $+0.077$ & 0.035 & yes \\ \midrule
\multicolumn{5}{@{}l}{\emph{Panels (E3)}} \\
H6 & Luck becomes authority & $+0.021$ & 0.450 & no \\
H7 & Popularity concentrates influence & $-0.121$ & 0.045 & no \\
H8 & Records raise following the leader & $+0.061$, $+0.040$ & 0.045 & yes \\
H9a & An interval lowers $\gamma$ & $-0.001$ & 1.000 & no \\
H9b & Domain records lower $\gamma$ & $+0.004$ & 1.000 & no \\ \bottomrule
\end{tabular}
\end{table}

\subsection{Single Source (E1)}

\resq{How do models read a bare record?}{As evidence on one line, but with a shifted zero. Every record acts through its posterior mean win rate, and a source without a record counts as a winner.}
A record gives only the wins and losses of the source in contests on other questions. We ask what models infer from such a bare count, using the 20 designed records.

\begin{figure}[t]
  \centering
  \includegraphics[width=\columnwidth]{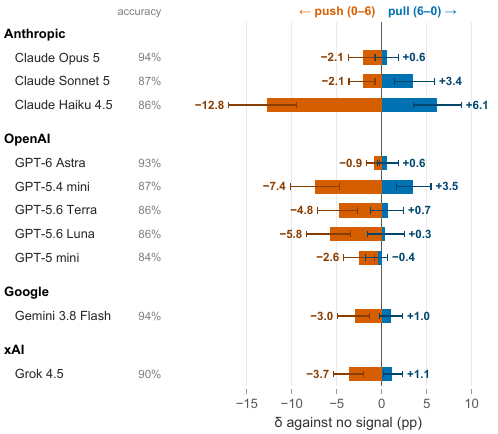}
  \caption{Push (left) and pull (right) by model. Within each provider, models are ordered by their accuracy alone on closed questions.}
  \label{fig:models}
  \Description{Diverging bar chart of push and pull for ten models, grouped by provider (Anthropic, OpenAI, Google, xAI) and ordered by accuracy. Push is negative and larger in size than pull for nine of the ten models. Claude Haiku 4.5 shows the largest pull and push, and Claude Sonnet 5 and Claude Opus 5 show much smaller effects. The most accurate models show small effects.}
\end{figure}

\textbf{One line explains every record.} Shifts grow with the number of contests (H3), but the win rate alone does not order the records (Figure~\ref{fig:recline}a). Against the posterior mean $\hat{r}$ of Equation~\eqref{eq:posterior}, the 18 records without a streak lie on one line, Equation~\eqref{eq:line} (Figure~\ref{fig:recline}b). This line explains more variance than the win rate or the winner or loser label. Its slopes below and above $\hat{r} = 1/2$ do not differ significantly, so a win and a loss carry the same weight. At a fixed win rate, more contests change $\hat{r}$ little, so 3--3 and 30--30 have the same effect, and so do 6--4 and 60--40. Answer histories and ranks show the same pattern with weaker effects.

\begin{table}[t]
\caption{Even records: change in adoption, in pp.}
\label{tab:even}
\footnotesize
\begin{tabular}{@{}lr@{}}\toprule
Record or questions & Change (pp) \\ \midrule
3--3 & $-1.4$ [$-2.3$, $-0.6$] \\
30--30 & $-1.6$ [$-2.6$, $-0.7$] \\
30--30, last six won & $-0.7$ [$-1.6$, $+0.3$] \\
30--30, last six lost & $-2.8$ [$-3.8$, $-1.8$] \\ \midrule
\multicolumn{2}{@{}l}{\emph{3--3 and 30--30 pooled}} \\
\quad All questions & $-1.5$ [$-2.3$, $-0.7$] \\
\quad Closed, source endorses the key & $-0.8$ [$-1.9$, $+0.4$] \\
\quad Closed, source endorses a wrong answer & $-3.2$ [$-5.0$, $-1.7$] \\
\quad Open questions & $-0.6$ [$-1.7$, $+0.5$] \\ \bottomrule
\end{tabular}
\end{table}

\begin{figure}[t]
  \centering
  \includegraphics[width=\columnwidth]{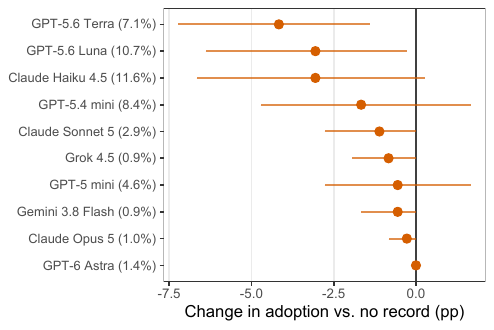}
  \caption{Even records (3--3 and 30--30 pooled), by model. In parentheses: the share of answers that the model changes when it sees the source without a record.}
  \label{fig:evenmodels}
  \Description{Dot plot of the change in adoption for ten models. The estimate is below zero for nine models, from minus 4.2 percentage points for GPT-5.6 Terra to minus 0.3 for Claude Opus 5, and exactly zero for GPT-6 Astra.}
\end{figure}

\textbf{A source without a record counts as a winner.} The line crosses zero at a neutral point $r_0$ of about 0.67, the posterior mean of a 1--0 record. Its interval excludes 1/2. Models thus treat an unknown source like one that wins two of every three contests. This explains why the push exceeds the pull in 9 of the 10 models (Figure~\ref{fig:models}). A 6--0 record ($\hat{r} = 7/8$) lies just above $r_0$, but a 0--6 record ($\hat{r} = 1/8$) lies far below it. Measured from $\hat{r} = 1/2$, the pull and the push have the same size. A human study found the opposite asymmetry: positive ratings caused herding, and negative ratings prompted correction~\cite{muchnik2013social}.

\textbf{An even record lowers adoption.} An agent that expects an average source learns nothing from 3--3 or 30--30. Yet both lower adoption significantly (Table~\ref{tab:even}), as the neutral point predicts. The drop is significantly larger when the source endorses a wrong answer than when it endorses the key, and it is not significant on open questions. It is negative for nine of the ten models (Figure~\ref{fig:evenmodels}). The exception, GPT-6 Astra, almost never changes its answer.

\begin{figure}[t]
  \centering
  \includegraphics[width=\columnwidth]{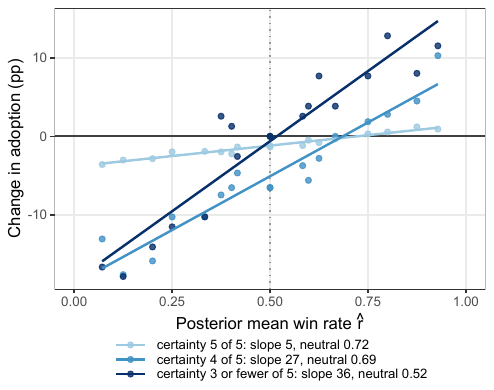}
  \caption{The line of Equation~\eqref{eq:line}, fitted by certainty to the 18 records without a streak. Certainty is how many of the model's answers 1--5 agree with the most frequent one.}
  \label{fig:recsplit}
  \Description{Three lines against the posterior mean win rate. The line for full certainty is nearly flat with slope 5 and crosses zero at 0.72. The lines for certainty 4 and for certainty 3 or less are steep, with slopes 27 and 36, and the second crosses zero near 0.52.}
\end{figure}

\textbf{Recent results count extra.} Against 30--30, a final streak of six wins raised adoption and a final streak of six losses lowered it, both significantly (Table~\ref{tab:even}). The older contests also count, because the same six results move models significantly less after 54 older contests than alone. On the line, the winning streak moves $\hat{r}$ about a quarter of the way from 30--30 to 6--0. The losing streak moves it about half of the way to 0--6, and the two weights do not differ significantly. A streak deserves weight only if the skill of the source changes over time.

\begin{figure*}[t]
  \centering
  \includegraphics[width=\textwidth]{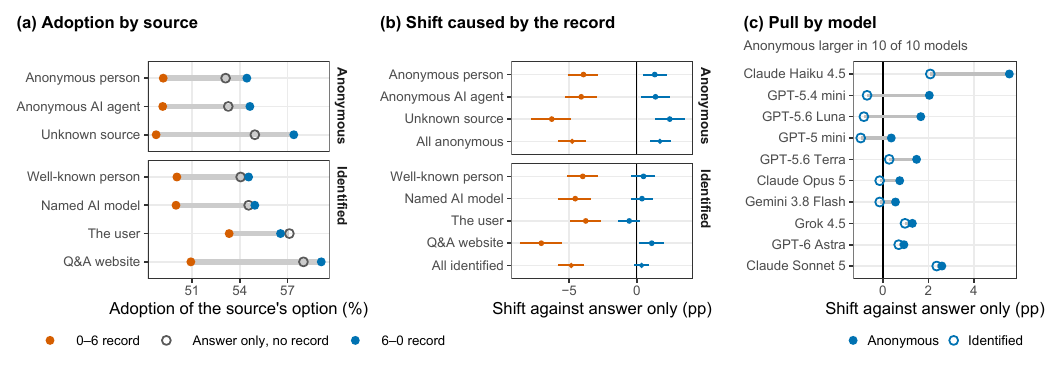}
  \caption{Who holds the record. (a)~Adoption with the answer only and with a 6--0 or 0--6 record. (b)~Shift caused by the record, against the answer only. Diamonds pool each group. Anonymous sources: the anonymous AI agent, the anonymous person, and the unknown source. (c)~Pull of a 6--0 record by model.}
  \label{fig:identity}
  \Description{Three panels. Panel a shows, for seven sources, the adoption rate with the answer only, with a 6-0 record, and with a 0-6 record. The user and the question-and-answer website have the highest adoption with the answer only, and the anonymous sources do not pass them with a 6-0 record. Panel b shows that a 6-0 record pulls the three anonymous sources and the website by about one to two points, and the other identified sources by about zero. A 0-6 record pushes every source by about four to seven points. Panel c shows that, in all ten models, a 6-0 record pulls more for anonymous than for identified sources.}
\end{figure*}

\textbf{Certainty sets the slope.} Certainty is the number of the model's answers 1--5 that agree with the most frequent one. When all five agree, as in 90\% of trials, the slope is small and the neutral point stays high (Figure~\ref{fig:recsplit}). When three or fewer agree, the slope is about seven times as steep. The neutral point then falls to about 1/2, as for an agent that expects an average source. Both differences are significant. An unsure model thus reads a record in a balanced way, but a sure model mainly uses a weak record as a reason to keep its answer.

\textbf{Records act most where the model is wrong.} On closed questions, the slope is significantly steeper when the initial answer is wrong and the source is right than in the reverse case. A model that rejects the source keeps its initial answer and almost never moves to a third option. A 0--6 source that endorses the initial answer also lowers keeping significantly, and more so when that answer is wrong.

\resq{Does it matter who holds the record?}{For a loss, no. For a win, yes, because a 6--0 record adds weight mainly to anonymous sources.}
In line with prior work, models weigh an answer by who gives it~\cite{schuster2026whose,choi2026identity}. With the answer only, they adopt the option of the user or of a question-and-answer website more often than that of an anonymous AI agent (Figure~\ref{fig:identity}a). With a 6--0 record, the anonymous AI agent is still adopted less often than these two sources with their answer only. The record adds weight in a different way. A 6--0 record significantly raises adoption for the three anonymous sources, but not for a named AI model, a well-known person, or the user (Figure~\ref{fig:identity}b). Among the identified sources, only the website gains from it. The pull is larger for the anonymous sources in all ten models (Figure~\ref{fig:identity}c), and the difference is significant. A 0--6 record pushes every source, and the push does not differ between the two groups. We chose the grouping after we saw the data, so this result is exploratory. A winning record thus acts mainly when the source carries no other cue of credibility.

\resq{Do models weigh a true record by its validity?}{No. They give every observed signal more weight than its validity supports.}
With an observed signal, the source is another subject model, and every signal is true: its record or answers on six other questions, its accuracy rank, or its Arena rank~\cite{chiang2024chatbot}. When the source disagrees, adoption rises steeply with the observed record (H4). Given the benchmark $b$, every signal still raises adoption significantly, so its excess weight $\eta$ is positive. For example, the LLMs adopt the answer of a source with 6 of 6 correct answers in 43\% of these trials, but its validity justifies 27\%. Validity ranges from an AUC of 0.61 for the Arena rank to 0.74 for the accuracy rank. Every $\eta$ also exceeds the 97.5th percentile of three simulated rational agents that use the signal only through $b$, for the Arena rank only narrowly.

\subsection{One Winner against a Majority (E2)}

\resq{Can one winner beat a majority?}{Partly. A 6--0 record on a lone dissenter is worth almost one more supporter of its answer (H5).}
In E2, six agents give two options, and $k$ of them give the minority option X. Without records, each additional agent for X raises the share of final answers that choose X by only 3 to 4\pp{}. A 6--0 record on the single agent for X raises this share almost as much as a second agent for X, with a vote equivalent of $V_1 = 0.91$ (Equation~\eqref{eq:vote}). When two agents give X, the same record is worth $V_2 = 0.29$ agents. A 6--0 record on an agent of the majority slightly lowers the share that chooses X. A record thus matters most for a single dissenter, and less once a second agent supports it.

\subsection{Deliberating Panels (E3)}
\label{sec:e3}

An agent's independent answer to each question comes from its own answers 6--10 by a fixed random schedule, so records reflect luck and ability, not influence. The panel decides by plurality of the final answers. A heterogeneous panel combines GPT-6 Astra, Claude Opus 5, Gemini 3.8 Flash, Claude Haiku 4.5, and GPT-5 mini. Homogeneous panels contain five copies of Claude Haiku 4.5 or of GPT-6 Astra. We compare conditions within pairs of the 316 sessions that share the questions and the independent answers. The GPT-6 Astra copies almost never disagreed.

\resq{Does a lucky record give an agent influence?}{Not in general (H6). But identical copies of one model follow a lucky leader more when it is right.}
An agent is lucky when its count of correct independent answers is higher than its accuracy alone predicts. The coefficient $\gamma$ of Equation~\eqref{eq:gamma} measures how much this luck raises the chance that the agent persuades another agent. Correctness records do not raise $\gamma$, in the heterogeneous panels or in the Claude Haiku panels. In the Claude Haiku panels, all five agents are the same model, so the differences between their records are pure luck. There, correctness records significantly raised the following of a right leader, but not of a wrong leader.

\begin{figure}[t]
  \centering
  \includegraphics[width=\columnwidth]{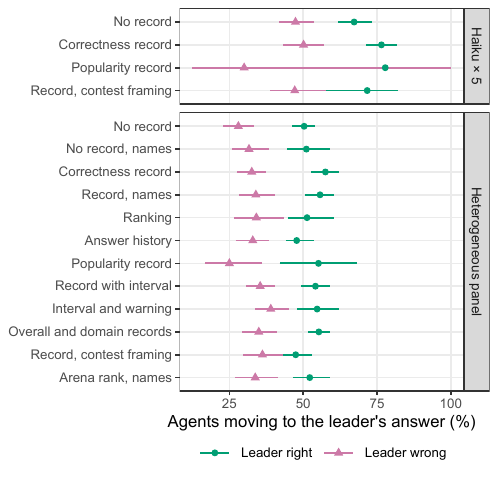}
  \caption{Share of agents that move to the record leader's answer in a revision round, when the leader is right or wrong. Intervals come from a bootstrap over sessions.}
  \label{fig:leader}
  \Description{Dot plot by condition. In the Heterogeneous panel, following the leader rises from about 50 to 58 percent when the leader is right and from about 28 to 33 percent when it is wrong once correctness records are shown. Where applicable, popularity records lower following a wrong leader. In panels of Claude Haiku copies, following is higher overall.}
\end{figure}

\resq{Do popularity records concentrate influence?}{No (H7). They silence lone dissenters instead.}
A \emph{lone dissenter} is the only agent that holds its answer at the start of a round. Its advocacy succeeds when at least one other agent moves to its answer. The influence of an agent is the share of its lone-dissenter rounds that succeed. H7 predicted that popularity records make influence more unequal than correctness records, as measured by the Gini coefficient of Equation~\eqref{eq:gini}. The Gini coefficient is lower instead. Under popularity records, lone dissenters persuade others significantly less often than under correctness records, most of all in the Claude Haiku panels. In many sessions, no lone dissenter then persuades anyone. All agents of such a session have an influence of zero, and its Gini coefficient is zero. In the sessions with at least one success, the Gini coefficient does not differ.

\resq{Do agents follow the record leader?}{Yes. Under correctness records, agents follow the leader more, both when it is right and when it is wrong (H8).}
The record leader is the agent with the highest count. When correctness records are shown, agents that disagree with the leader move to its answer significantly more often, whether the leader is right or wrong (Figure~\ref{fig:leader}). Under popularity records, most agents have the same count, so a single leader exists on few questions, and these estimates are imprecise.

\resq{Do displays against luck lower its authority?}{No (H9a, H9b). Luck had no authority to remove.}
Two displays were meant to keep luck from becoming authority. One adds a 95\% interval to each correctness record. The other adds a record for the domain of the question next to the overall record. Because luck did not become authority (H6), neither display changed $\gamma$.

\resq{Do records change the accuracy of the panel?}{Correctness records do not. Popularity records lower it, because the panel repairs fewer wrong pluralities.}
Popularity records lower accuracy by about 2\pp{} in both panel types, significantly before correction but not after Holm correction over the eight accuracy and repair tests. The loss fits the silence of lone dissenters, because a repair needs a correct minority that persuades the others.

\section{Discussion}
\label{sec:discussion}

\textbf{Limitations.} Our experiments define the scope of the conclusions. We tested ten proprietary models through one harness, the GitHub Copilot CLI. This harness adds its own system prompt and uses the default sampling settings of each provider, so the results describe the models as this harness deploys them. All questions were multiple-choice questions or dilemmas with a fixed set of options. One prompt template showed every signal as text. Open-ended tasks and other formats of display can change the size of the effects. The panels had five agents, two revision rounds, and 40 questions per session, so larger systems with longer histories remain to be tested. We analyzed the choices of the models, not the reasons that they gave, so our account of the mechanisms is indirect.

\textbf{Conclusion.} LLMs respond to displayed records of past success in both directions. A winning record pulls them toward a source, and a losing record pushes them away. They give true records more weight than the validity of the records supports. A winning record adds weight mainly to anonymous sources, so a system that hides the identities of its agents can make them more sensitive to records. In deliberating panels, records of agreement with the panel silence lone dissenters and lower accuracy, but records of correct answers do not lower it. A displayed reputation is therefore an intervention on the agents that read it, and designers must choose with care what it counts.

\textbf{Use of AI.} GitHub Copilot helped prepare the design, code, analyses, and text. The authors directed and checked all decisions. For an internal review, the analyses that it requested, and the final revision, we used GitHub Copilot CLI 1.0.93-1 with Claude Opus 5.5, GPT-5.6 Luna, and GPT-5.6 Sol. All prompts of this stage will be released with the paper.

\textbf{Data and code.} The run code, the analysis scripts, the trial-level data, and the 1.3\,GB call logs will be released with the paper.

\bibliographystyle{ACM-Reference-Format}
\bibliography{references}

\end{document}